# Electrically Tunable Correlated Spin Gaps in Rhombohedral Graphene

Dasol Kim[1], Junseok Seo[1], Jiangxu Li[2], Zhengguang Lu[1], Tonghang Han[1], Yuxuan Yao[1], Wei Xu[1], Samuel H. Aronson[1], Jixiang Yang[1], Shenyong Ye[1], Jackson P. Butler[1], Kenji Watanabe[3], Takashi Taniguchi[4], Christopher Homes[5], G. L. Carr[5], Zhenxian Liu[6], Raymond Ashoori[1], Fan Zhang[2], Long Ju[1*]

1. Department of Physics, Massachusetts Institute of Technology, Cambridge, Massachusetts, USA.

2. Department of Physics, The University of Texas at Dallas, Richardson, TX, USA.

3. Research Center for Electronic and Optical Materials, National Institute for Materials Science, 1-1 Namiki, Tsukuba 305-0044, Japan.

4. Research Center for Materials Nanoarchitectonics, National Institute for Materials Science, 1-1 Namiki, Tsukuba 305-0044, Japan.

5. National Synchrotron Light Source II, Brookhaven National Laboratory, Upton, NY, USA.

6. Department of Physics, University of Illinois Chicago, Chicago, IL, USA.

[*] Email: longju@mit.edu

## Abstract:

**Two-dimensional crystalline and moiré materials have emerged as highly tunable platforms to study interaction-driven electronic states. While DC transport identifies a plethora of correlated insulating and metallic states, their energy scales and symmetry fingerprints remain challenging to access with conventional spectroscopy in micron-scale, dual-gated devices. Here we report synchrotron-based Fourier-transform infrared photocurrent spectroscopy of rhombohedral pentalayer graphene. Compared with a conventional Globar source, synchrotron radiation reduces the far-infrared measurement time by three orders of magnitude. We observe a correlated insulator at charge neutrality and zero displacement field, featuring an optical gap of 21 meV that shrinks with increasing temperature,**

**suggesting its many-body nature. Upon tuning the displacement field, we observe a splitting of the optical gap—a hallmark of a layer-antiferromagnetic ground state. Our work establishes a powerful spectroscopic tool for probing dual-gated two-dimensional material devices and addressing fundamental questions about correlated and topological phases.**

## Main text:

Collective quantum phases often emerge when interactions reorganize electronic degrees of freedom beyond the single-particle picture[1,2]. Across condensed-matter platforms, this reorganization can open excitation gaps, lift internal degeneracies and generate symmetry-broken states. Over the past decade, van der Waals heterostructures of two-dimensional (2D) materials have uncovered rich correlated electron phenomena[3–28], which have been explored largely through DC transport experiments. Within this rapidly expanding family of materials, rhombohedral multilayer graphene (RMG) is a particularly promising system that hosts a wide range of correlated and topological electron phases[29,30], both without and with moiré superlattice engineering[20–28,31–35]. For layer number $N > 3$, DC transport experiments of hBN-encapsulated RMG devices have established a correlated insulator state at charge neutrality (carrier density $n = 0$) and zero displacement field $D$[24–26], where single-particle calculations instead predict a semimetal ground state[29,36,37]. Increasing $D/\varepsilon_0$ to ~0.2 V/nm level reshapes the band structures and reveals additional interaction-driven regimes, including Chern insulator states[26,27], isospin-symmetry-broken metals[23,25,32] and multiple superconductors[31–34]. Beyond pristine devices, proximity-induced spin-orbit coupling extends the phase diagram further, enabling quantum anomalous Hall states with large Chern number[28,30]. This rich family of strongly correlated phases is driven by the extreme flatness of the two touching low-energy bands, which carry large topological winding numbers. These phases emerge at displacement fields well below the high-D regime, where the two bands are energetically separated and chiral superconductivity and fractional quantum anomalous Hall effect can emerge within a single conduction band[16,18,22].

Among these phases, the correlated insulator (CI) state at zero $D$ is particularly important for establishing and understanding the interaction-driven phase diagram of RMG. The Chern insulator states in tetra- and penta-layer RMG devices[26,27], and large-Chern-number QAH states in $WS_2$-proximitized device[28], have been understood as evolving from the zero-$D$ CI state by tuning $D$. In addition, the spin-polarized metallic states[35], orbital multiferroics[23,32] and several (unconventional) superconducting states[31–34] appear upon doping the same zero-$D$ CI state. However, key aspects of the CI state remain elusive. A leading candidate for this ground state is the layer antiferromagnet (LAF)[30,38], in which charge remains evenly distributed between the top and bottom layers while spins polarize oppositely across layers[12,24–26,35,39]. This motivates two central questions: what are the distinctive signatures of the LAF state and how would that evolve with $D$? What are the energy scales of electron correlation in this state and how does it change with temperature? Transport measurements are dominated by states near the Fermi level, thus providing only indirect and/or ambiguous information about the energy scale and remote states. Especially, the widely used method based on thermal activation to extract the gap energy suffers from disorders and inhomogeneity and can be hardly applied to a correlated gap that changes with temperature[40–44]. Energy-resolved spectroscopy provides a more direct approach to examining the CI state. However, almost all standard spectroscopy techniques fail to study the dual-gated RMG devices in the correlated regime, due to the buried layer-of-interest, micro-meter size, required low temperatures, and very small energy scales.

Here we report on infrared spectroscopy study of dual-gated rhombohedral pentalayer graphene (RPG) device, based on a Fourier-transform infrared (FTIR) photocurrent spectroscopy method described in previous reports[45,46]. By replacing the Globar source in previous works with the synchrotron radiation in this work, we obtained a 35-fold increase in signal-to-noise ratio (SNR) with an accessible spectral range down to 8 meV. We observed a spontaneously opened gap of 21 meV in the interband optical transition spectrum at zero $D$ and charge neutrality. The gap shrinks as the temperature increases, as expected for a correlated insulator ground state. By mapping the evolution of spectra as a function of $D$, we observed a peak-splitting that is characteristic of the previously proposed LAF state. At $D/\varepsilon_0 > 0.2$ V/nm, the spectrum recovers to a single peak that is consistent with a band insulator.

## Synchrotron-based FTIR photocurrent spectroscopy

Figure 1a shows the schematic of the measurement setup. The synchrotron beam passes through an FTIR spectrometer before being focused onto a dual-gated hBN-encapsulated graphene device. Compared to the previous works on similar measurements using Globar as the light source[45,46], we obtain a more tightly focused beam-spot that is determined by the diffraction limit of the synchrotron beam. To test the improvement of power density and signal-to-noise-ratio (SNR), we measured an AB bilayer graphene device with both Globar and synchrotron radiation. At the same $D$ (and thus the same bandgap size[47]), acquisition time, and cryostat temperature, the spectrum taken with synchrotron shows about 35 times higher SNR, as shown in Fig. 1b. Since SNR is proportional to $\sqrt{t}$, where $t$ is the measurement time, this improvement translates into a reduction of more than three orders of magnitude in the measurement time required to reach the same SNR.

Measurements on RPG further confirm the improvement (Methods and Extended Data Fig. 1). This enhanced measurement efficiency is essential for resolving low-energy spectral features associated with the correlated insulating state in RPG as shown in the following. In general, the synchrotron-based FTIR photocurrent spectroscopy technique suppresses experimental artifacts due to beam- or temperature-drift during a long averaging time, thus enabling systematic studies of correlated electron physics in dual-gated devices.

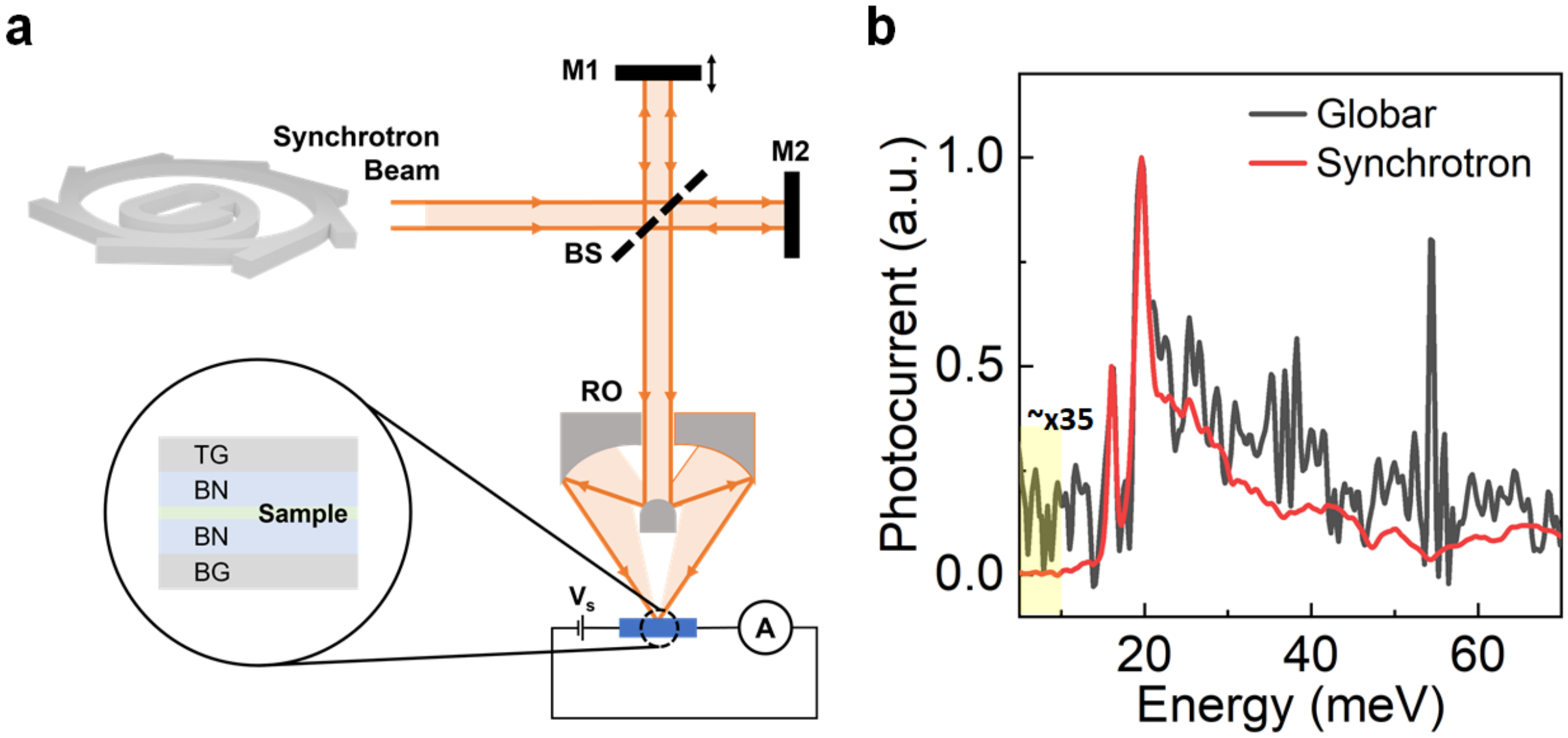

***Fig. 1 | Synchrotron-based FTIR photocurrent spectroscopy of 2D materials**. **a**, Schematic of the experiment setup. The synchrotron beam passes through an interferometer, which includes a beamsplitter (BS), a moving mirror (M1), and a static mirror (M2). The beam is then focused by a reflective objective (RO) onto the device, in which photocurrent signals are generated. In this work, we use dual-gated hBN-encapsulated graphene devices. **b**, Photocurrent spectra of bilayer graphene (BLG) averaged for ~2 min and taken with synchrotron radiation and Globar source, respectively. The BLG is set in a band insulator state by gating to $D/\varepsilon_0 = 0.21$ V/nm and zero $n$. Spectra are normalized to the main peak (20 meV) and the synchrotron source provides ~35 times smaller noise in the far-infrared region (yellow shading, see Methods). This substantial improvement of the signal-to-noise ratio (SNR) reduces the measurement time by more than three orders of magnitude and enables systematic investigations of correlated electron states with small energy scales.*

## Spectroscopic distinction between correlated and band insulators

We apply this synchrotron-based spectroscopy method to RPG, where the electron correlation effects are expected to be much stronger than in bilayer graphene owing to the significantly flatter bands and larger density of states[30,48]. We measured two RPG devices, denoted Device 1 and Device 2. Here we focus on Device 1, the optical image of which is shown in Fig. 2a. The transport and photocurrent spectroscopy data from Device 2 are qualitatively similar to those of Device 1, and are provided in Extended Data Figs. 2 and 3. The rhombohedral stacking is illustrated in Fig. 2b, showing two orbitals on the surface layers that dominate the low-energy electronic band structures. The single-particle band structures are shown in Fig. 2c, based on tight-binding calculations for interlayer potential difference $\Delta = 0$ and 20 meV, respectively. Figure 2d shows two-terminal resistance $R_{2t}$ measured as a function of $D$ by keeping the RPG at charge neutrality. Two insulating regimes are observed: one is located at $D/\varepsilon_0 = 0$ while the other is at above ~0.25 V/nm, corresponding to the CI and band insulator (BI) reported in previous works, respectively[24–26]. Figure 2e shows the normalized photocurrent spectra of CI and BI, taken at $D/\varepsilon_0 = 0$ and $-0.34$ V/nm, respectively (see Methods and Extended Data Figs. 4 and 5 for details of the normalization). Both spectra feature a peak at 21 meV below which the signal gradually diminishes.

Despite their similar peak energies, the two regimes exhibit distinct spectral shapes. In the BI regime, the spectrum exhibits a well-defined, sharp absorption edge, consistent with interband transitions across a gap set by the displacement-field-induced interlayer potential difference (see Methods and Extended Data Fig. 6). In contrast, in the CI regime the absorption edge is substantially broadened, and the spectral weight extends over a wider energy window around the onset. Such broadening of the band-edge absorption is frequently observed in correlation-driven insulating states, where electronic interactions re-distribute the low-energy spectral weight[1,46,49,50].

Figure 2g and f further show the temperature dependent spectra at $D/\varepsilon_0 = 0$ and $-0.34$ V/nm, respectively. In the BI case, the absorption peak remains at nearly the same energy at increased temperatures, showing only modest thermal broadening. This is consistent with a gap set mainly by the displacement field. In contrast, in the CI state, the peak red-shifts and broadens gradually with increasing temperature. This is consistent with the expectation for an interaction-induced gap in a correlated insulator that shrinks with increasing temperature[51,52].

We note that the 21 meV gap associated with the zero-$D$ CI is larger than the gap size extracted from thermal activation measurement[26,53]. Interaction-driven gaps extracted by transport spectroscopy in suspended rhombohedral graphene increase with layer number, from ~2 meV in bilayer[12] and ~6 meV in trilayer[24] to up to ~80 meV in tetralayer[54]. In this context, the gap size of 21 meV we observed is a reasonable value, considering both the reduction of the Coulomb interaction by hBN screening and its enhancement by the larger DOS in RPG. We also note that 21 meV is close to the recently reported tunnelling gap of 19 meV at the charge-neutrality point (CNP) of hBN-encapsulated rhombohedral tetralayer graphene[55]. However, our photocurrent spectroscopy offers two advantages that help understand the underlying physics. Firstly, the independently controlled $n$ and $D$ in our experiment clarify the $D$-dependence of optical gap at charge neutrality, impossible in the STM experiment due to entangled $n$ and $D$. Secondly, work-function mismatch and tip geometry can generate a substantial local electrostatic potential, which acts as an uncontrolled local displacement field and can change the measured gap[55].

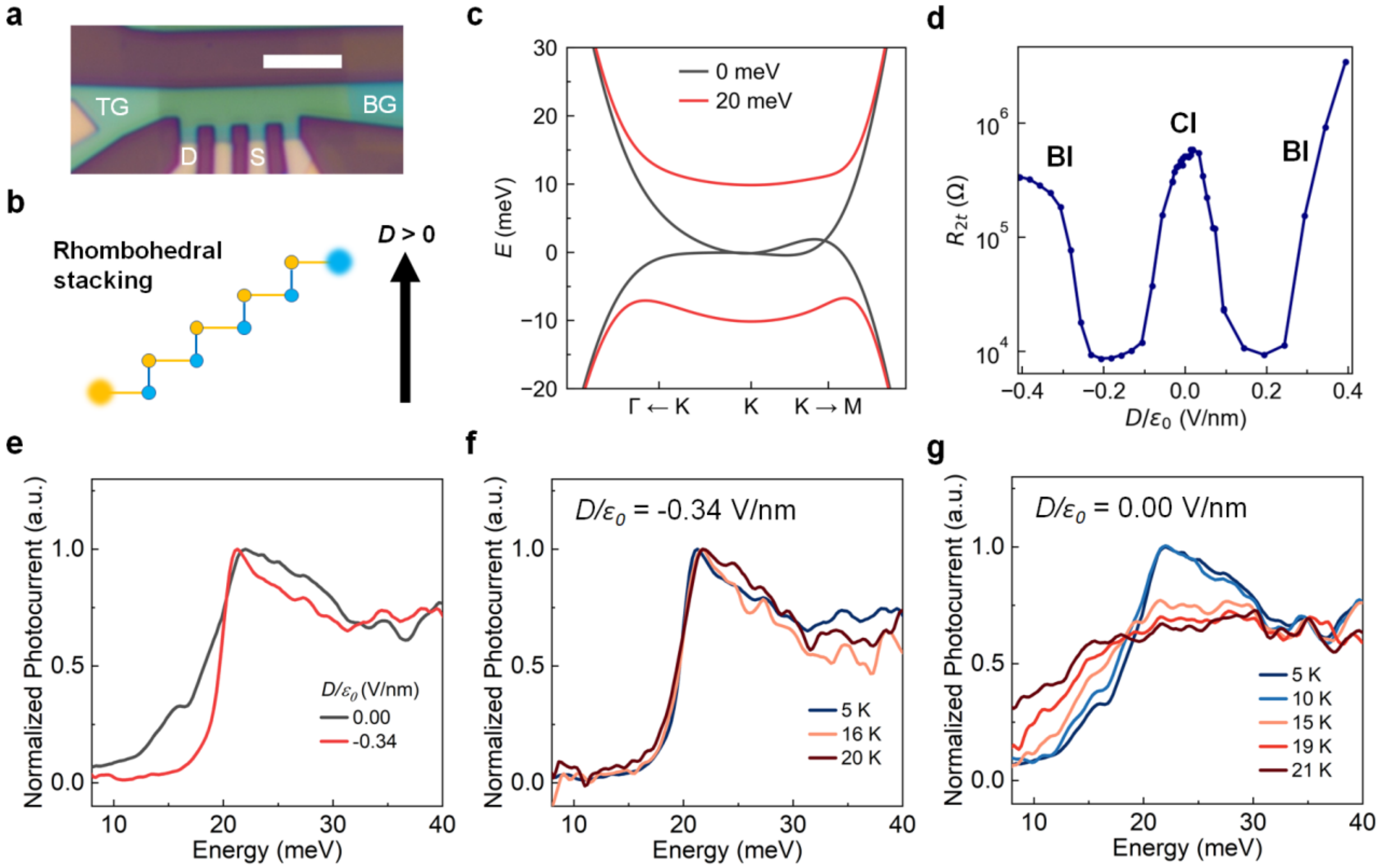

***Fig. 2 | Spectroscopic distinction between correlated and band insulators in RPG Device 1. a**, Optical micrograph of RPG Device 1. ‘TG’ and ‘BG’ label the top and bottom gates, and ‘S’ and ‘D’ label the source and drain electrodes used for the photocurrent measurements. Scale bar, 5 μm. **b**, Schematic of rhombohedral stacking. The yellow and cyan dots denote the sublattices A and B. The arrow indicates the positive displacement-field direction. **c**, Calculated low-energy electronic bands near the K point using the tight-binding model with the parameters in Extended Data Table 1. For interlayer potential difference $\Delta = 0$ meV (black curves), the bandgap is zero, and the device should be in a metallic ground state even at zero $n$. A non-zero $\Delta$ ($\Delta = 20$ meV, red curves) opens a single-particle band gap. **d**, Two-terminal resistance $R_{2t}$ measured at charge neutrality ($n = 0$ $cm^{-2}$) as a function of the displacement field $D$. The resistance curve reveals two distinct insulating regimes: a correlated insulating state (CI) near zero $D$, and a band insulating state (BI) that emerges at large $D$ values. **e**, Comparison of the photocurrent spectrum at $D/\varepsilon_0 = 0$ (black) and at $D/\varepsilon_0 = -0.34$ V/nm (red), chosen to have similar peak positions (~21 meV). The former spectrum exhibits a broader peak than that in the latter spectrum, indicating broadened electronic bands due to electron-electron interactions. **f**, Temperature-dependent BI spectra at $D/\varepsilon_0 = -0.34$ V/nm. The absorption peak remains at a fixed energy and exhibits only minor thermal broadening, as expected for a gap set mainly by $D$. **g**, Temperature-dependent CI spectra at $D/\varepsilon_0 = 0$. In contrast to the behavior in **f**, the peak red-shifts and broadens significantly with increased temperatures, as expected for a correlated gapped state.*

## *D*-dependent spectra evolution

To further understand states in the two distinct insulating regimes, we investigate how the photocurrent spectrum evolves with $D$. Figure 3a and b show normalized photocurrent spectra of Device 2 at selected $D$ values in the BI and CI regimes, respectively. In the BI regime, the dominant absorption peak maintains the same shape and blue-shifts with increasing $D$. In contrast, in the CI regime, the single absorption peak at zero $D$ splits into two branches that red-shifts and blue-shifts with increasing $D$, respectively. To systematically present the evolution across the CI and BI regimes, Fig. 3c shows a two-dimensional color map of normalized photocurrent spectra versus $D$ and photon energy. We mark the characteristic energies of the spectral features with black squares and red circles in Fig. 3a and b, respectively, and summarize the extracted values in Fig. 3d (see Methods and Extended Data Fig. 7 for details of the extraction procedure). We performed this $D$-dependent measurement for both signs of $D$ on both devices and observed similar trends versus $|D|$ as shown in Fig. 3 (see Extended Data Fig. 8).

The blue-shift of the peak in the BI regime with increasing $|D|$ is consistent with the single-particle picture of band structure evolution of RPG, which predicts a larger gap under larger interlayer potential difference $\Delta$. The unexpected peak splitting in the CI regime, particularly the red shift of one branch with increasing $|D|$, deviates from the single-particle picture. This unusual $D$-field-induced splitting of the spectral feature has not been reported in previous experiments and provides a distinctive optical signature of the CI state—reflecting not only the lowest-energy excitations in an insulator state, but larger-energy excitations originating from and/or ending at states away from the immediate neighborhood of the gap. We note that the blue-shifted feature in the CI regime already reaches ~25 meV at $D/\varepsilon_0$ = 0.071 V/nm, substantially exceeding the peak energy in the BI regime at $D/\varepsilon_0$ = 0.265 V/nm. No additional higher-energy peak or bump is discernible in the spectra of the BI regime beyond the main peak.

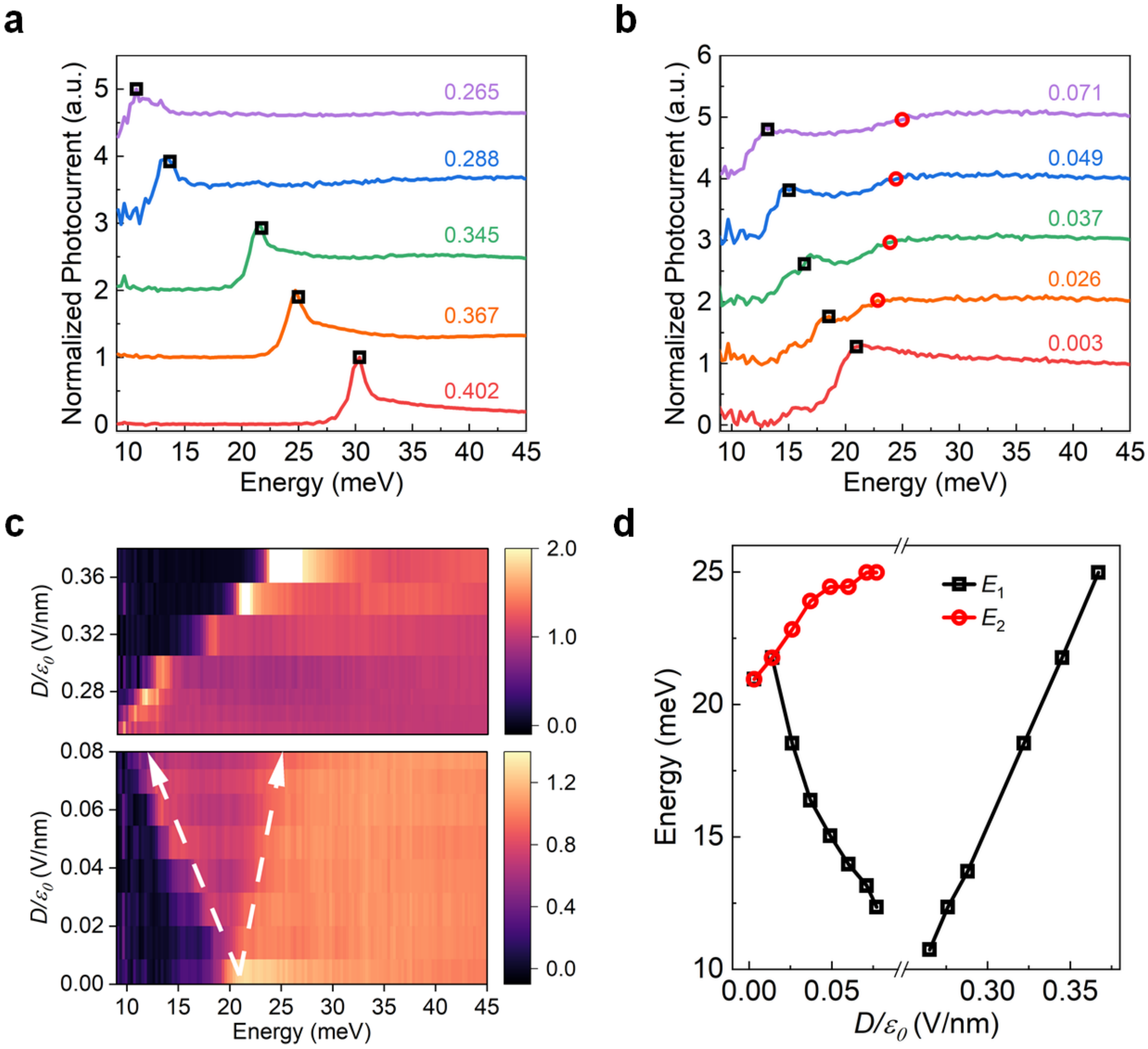

***Fig. 3 | Displacement-field dependent evolution of spectra in RPG Device 2. a, b,*** *Representative spectra in the band-insulator (BI) (a) and correlated-insulator (CI) (b) regimes. Black squares and red circles mark the extracted peak or bump energies, and the spectra are vertically offset for clarity.* ***c***, *Two-dimensional color map of the normalized photocurrent spectra as a function of D and photon energy. The plot visualizes the evolution from the low-field CI regime (bottom) to the high-field BI regime (top). The white dashed arrows mark the splitting of the spectral feature away from zero D.* ***d***, *Peak or bump positions extracted from the spectra in* ***c*** *(representative spectra in* ***a*** *and* ***b***) *plotted versus displacement field. The two branches (*$E_1$ *and* $E_2$*) are degenerate near zero D and split with increasing D in the CI regime, with* $E_1$ *red-shifting and* $E_2$ *blue-shifting. At higher D, the BI peak energy blue-shifts with increasing D.*

## Identifying the LAF ground state

To identify the insulating phase near $D = 0$, we consider the interaction-driven gapped phases in RMG[30]. The wavefunctions of low-energy states in RMG reside primarily on the two outermost layers, and Coulomb interactions can generate a spontaneous mass term, opening a correlated gap. The resulting insulating phases, including the LAF, QAH, layer-polarized insulator (LPI), and quantum spin Hall (QSH) states, can be distinguished by their broken symmetries and topological invariants, which are determined by the signs of the spontaneous gaps across the four spin-valley branches[30,38].

Our transport signatures constrain the possible ordered state. The zero-$D$ state is strongly insulating, with both four-terminal and two-terminal resistances exceeding 100 kΩ for $T \leq 2$ K (Methods and Extended Data Fig. 2). This behavior disfavors the QAH and QSH states, which are expected to support quantized edge conduction, leaving the LAF and LPI states as the two candidates, as illustrated in Figure 4a. In the LPI state, all spin-valley branches share the same layer polarization, so $D$ modifies their gaps in the same way, preserving a single spin-valley-degenerate optical gap. In contrast, the LAF state remains layer balanced in its total charge distribution, while opposite spin branches polarize toward opposite outermost layers, corresponding to opposite spontaneous gaps. Consequently, $D$ modifies the two spontaneous gaps differently, lifting their degeneracy and producing distinct optical transition energies. This spin-dependent layer polarization thus provides a key distinction between the LAF and LPI states.

To account for many-body interaction effects, we calculate this optical fingerprint within a self-consistent Hartree–Fock framework (see Methods). The non-interacting model is informed by first-principles calculations of RPG and accurately captures the trigonal warping effect (see Methods). The interlayer potential difference between the two outermost layers, $\Delta$, serves as the theoretical counterpart to the experimental displacement field $D$. For each value of $\Delta$, we converge solutions initialized in the LAF and LPI phases and compare their total mean-field energies. We find that the LAF phase is the ground state at $\Delta = 0$, with a quasiparticle gap of 19.0 meV at K/K’ and 15.35 meV globally, and that increasing $\Delta$ drives a first-order transition to the LPI phase[38,57–59]. We then calculate the longitudinal sheet conductivity from the Kubo–Greenwood formula and obtain the optical absorbance from its real part (Methods). Because the measured photocurrent also depends on photocarrier collection and relaxation processes that are not captured by our model, the following comparison focuses on the resonance energies and their evolutions with $\Delta$ and $D$, rather than on the absolute photocurrent magnitudes.

The calculated absorbance map in Fig. 4b reproduces the key experimental findings. At $\Delta = 0$, a single resonance splits into two branches as $\Delta$ increases within the LAF regime. The lower-energy branch red-shifts, while the upper-energy branch blue-shifts, because the $\Delta$-induced interlayer potential difference partially compensates the spontaneous gap of one spin branch while reinforcing that of the other. At sufficiently large $\Delta$, the optical spectrum of the LPI state reconstructs into a single dominant branch whose peak energy increases with $\Delta$. The abrupt change between the two spectral patterns in Fig. 4b reflects the first-order LAF-to-LPI phase transition in our calculation, accompanied by discontinuous jumps in spin-resolved layer polarizations and quasiparticle gaps. We note that experimental spectra are not available for $0.10 < |D|/\varepsilon_0 < 0.23$ V/nm due to the very large noise of the semimetallic states, so the present data do not test the order of the transition directly.

The microscopic origin of these spectral features becomes clear upon examining the layer-resolved quasiparticle band structures shown in Fig. 4c. At $\Delta = 0$, the optical transition energies of the two spin branches are degenerate in the LAF state, despite their opposite layer polarizations and opposite spontaneous gaps. At $\Delta = 5$ meV, the two spin branches of the LAF state develop different gap sizes, giving rise to red- and blue-shifted optical resonances. At $\Delta = 15$ meV, the LPI state is energetically favored. Both spin branches then exhibit the same layer polarization, and the optical response recovers a single dominant gap scale.

Taken together, the strongly insulating transport, and the two oppositely dispersing optical gap branches under $D$ provide spectroscopic evidence for identifying the zero-$D$ insulator as the LAF ground state.

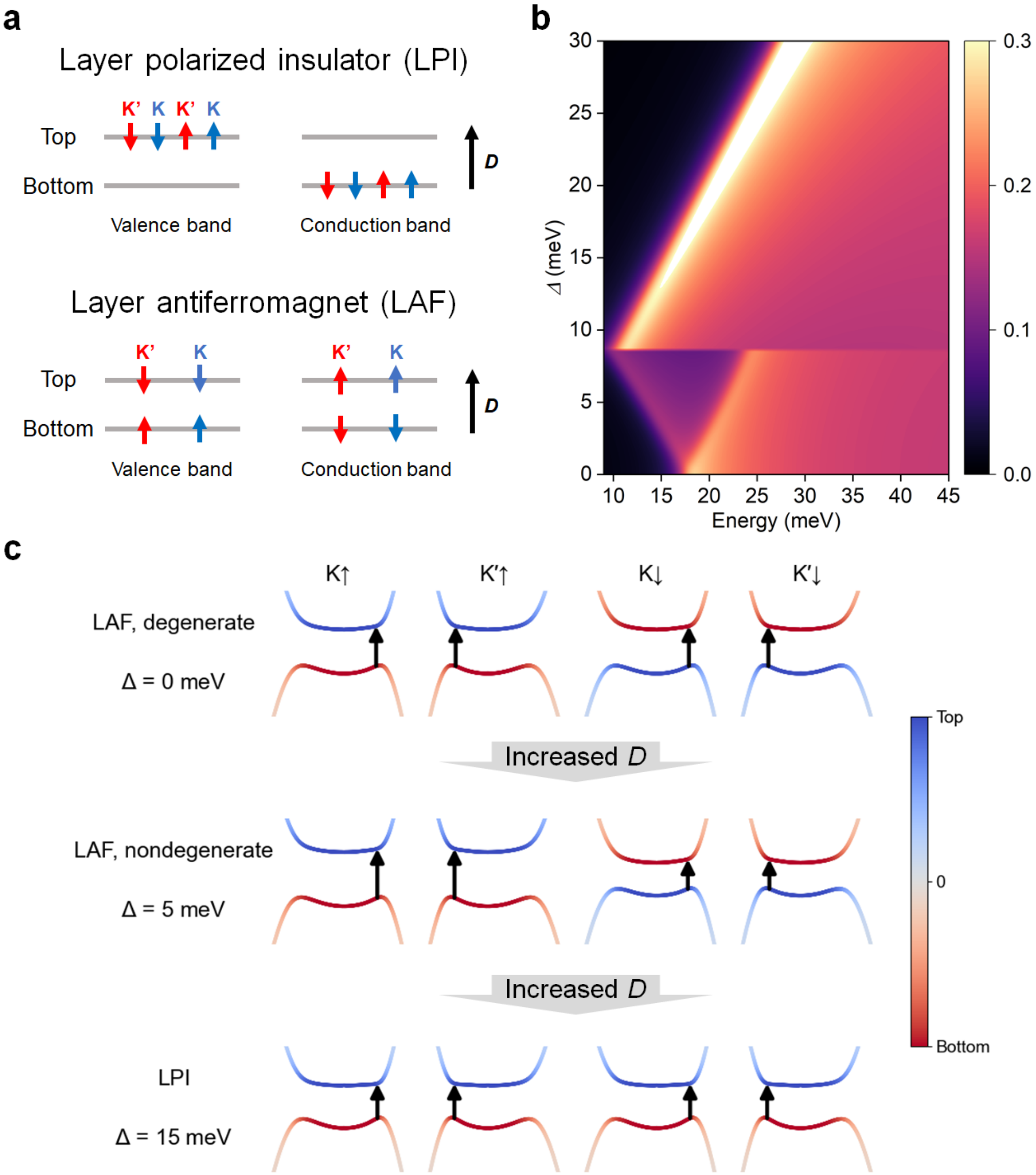

***Fig. 4 | Theoretical modeling and optical transitions of layer-antiferromagnetic insulator. a,*** *Schematic of the layer-polarized insulator (LPI) and layer-antiferromagnetic insulator (LAF) states. In the LPI state, the valence and conduction bands are layer-polarized toward opposite outermost layers under D. In the LAF state, the charge distribution remains layer balanced, while spin flavors are oppositely polarized between the top and bottom layers.* ***b,*** *Calculated optical absorbance as a function of interlayer potential difference* $\Delta$ *and photon energy, using self-consistent Hartree-Fock quasiparticle bands. The zero-*$\Delta$ *absorption resonance splits into red- and blue-shifting peaks with increasing* $\Delta$ *in the LAF state, whereas in the LPI state, the spectrum reconstructs into a single resonance that blue-shifts with increasing* $\Delta$*.* ***c,*** *Calculated quasiparticle bands and dominant optical transitions (black arrows) for* $\Delta = 0$ *meV (LAF, spin degenerate), 5 meV (LAF, spin nondegenerate), and 15 meV (LPI). Band color represents the calculated top/bottom (blue/red) layer polarization.*

# Conclusion

Our results identify the zero-$D$ insulating state in RMG as an interaction-driven LAF insulator. This provides a spectroscopic foundation for microscopic theories of RMG[30,58], in which the spin and valley degrees of freedom can reorganize into emergent phases, such as superconducting (SC)[31–34], multiferroic (MF)[23,25,32] and QAH phases[26,27], accessible from the LAF state through electrostatic tuning. Although the emergence of superconductivity upon doping an antiferromagnetic insulator is reminiscent of high-temperature cuprate superconductors[60], the LAF–MF and LAF–QAH transitions are distinctive features of RMG.

More broadly, synchrotron-based FTIR photocurrent spectroscopy makes high-SNR far-infrared spectroscopy practical for micron-scale, dual-gated van der Waals heterostructures. This capability could be used to address central questions in 2D quantum materials: how many-body gaps evolve under electrostatic, magnetic and thermal tuning, and what microscopic origins give rise to broken-symmetry insulating states. For example, in RMG/hBN moiré systems, this photocurrent spectroscopy could probe the moiré-induced reconstruction of the low-energy bands and clarify how moiré potentials and interactions generate isolated Chern bands that support integer and fractional quantum anomalous Hall states[16–18,61–64].

# Methods

## Device fabrication

Rhombohedral graphene devices were fabricated as dual-gated van der Waals heterostructures to enable independent control of carrier density and displacement field. Few-layer graphene and hBN flakes were mechanically exfoliated onto $SiO_2$/Si substrates. Candidate pentalayer regions were identified by near-field infrared microscopy[65] and Raman spectroscopy[66] to select rhombohedral-stacked domains. The heterostructures were assembled using a dry-transfer procedure. The stack was patterned into a Hall bar geometry by electron-beam lithography and reactive-ion etching. Cr/Au was deposited for electrical connections to the source, drain and gate electrodes.

## Electrical transport measurements

Transport data shown in the main text were acquired as two-terminal resistance measurements in a Cryoindustries flow cryostat. The temperature during these measurements was 4–5 K, as read by the cryostat thermometer. An AC excitation of 100 μV at $f \approx 22$ Hz was applied, and the response was measured using a Stanford Research Systems SR850 lock-in amplifier. Additional transport measurements were performed on Device 1 in an Oxford Instruments Heliox $^3He$ cryostat at 300 mK using Stanford Research Systems SR865A lock-in amplifiers (Extended Data Fig. 2a,b), and on Device 2 in a superconducting magnet cryostat at 2 K using an SR830 lock-in amplifier (Extended Data Fig. 2c), with an AC excitation at $f = 17.777$ Hz in both systems. Extended Data Fig. 2 shows the four-terminal resistance $R_{xx}$ and two-terminal resistance $R_{2t}$ of Device 1 at 300 mK and $R_{2t}$ of Device 2 at 2 K as a function of $n$ and $D$. Both devices show a strongly insulating region centred at $n = D = 0$, where $R_{xx}$ and $R_{2t}$ exceed 100 kΩ. Because this insulating behaviour appears in both four-terminal and two-terminal measurements, the high resistance reflects the state of the device rather than the contact resistance. At larger $|D|$, a band-insulating region develops near charge neutrality.

## Synchrotron-based FTIR photocurrent spectroscopy

Far-infrared photocurrent spectra were measured in the same Cryoindustries flow cryostat at 4 - 5 K (cryostat thermometer reading) using synchrotron radiation at NSLS-II in Brookhaven National Laboratory. Measurements were carried out at two beamlines, MET and FIS. In both beamlines, a Bruker Vertex 80v vacuum FTIR interferometer was used to get spectra. The beam from interferometer was focused onto the device by reflective objective, while the device-generated photocurrent served as the detector signal. The photocurrent from the device was converted to a voltage using a DL1211 current amplifier, and the FTIR spectrometer recorded this amplified voltage as the interferometric signal. The interferogram acquired in the photocurrent channel was Fourier transformed to obtain the photocurrent spectrum as a function of photon energy.

## Signal-to-noise comparison

To compare synchrotron radiation with a conventional Globar source, photocurrent spectra were acquired from the same device on the same day and at the same experimental station, using the same cryostat, gate configuration, detection electronics, and acquisition setting. For Fig. 1b, each spectrum was normalized to its main peak, and the noise amplitude was evaluated in a spectral region (5-10 meV) without an intrinsic device response. The synchrotron spectrum exhibited a ~35-fold smaller noise amplitude than the Globar spectrum. As an independent check, two spectra were acquired consecutively on RPG Device 2 under identical conditions for each source, each spectrum was normalized to its main peak, and one was divided by the other. Without noise this ratio would be a flat 100% line, so its standard deviation measures the noise. Over 30–40 meV, this analysis gives a ~40-fold higher SNR for synchrotron radiation (Extended Data Fig. 1). The higher spectral radiance and spatial coherence of synchrotron radiation enable more efficient focusing onto the device. The 30 meV photon energy corresponds to wavelengths of ~40 μm, for which a nominal $NA = 0.5$ gives diffraction-limited Airy-disk diameters of ~100 μm. Compared with a 1-mm Globar spot, this corresponds to an ideal illuminated-area ratio of ~100 at 30 meV. In practice, different factors—including imperfect synchrotron-beam alignment and incomplete filling of the objective pupil—can reduce the measured SNR enhancement relative to this ideal geometric estimate.

## Normalization procedure of photocurrent spectrum

To compare spectra acquired at different displacement fields and temperatures, each raw photocurrent spectrum was divided point by point by a reference spectrum measured at charge neutrality under the same optical configuration. The reference was taken in the small-gap band-insulator regime, typically at $D/\varepsilon_0 = 0.24–0.25$ V $nm^{-1}$, where the spectral peak was below 7 meV and the intrinsic device response was smooth over the measured 8–60 meV window. This ratio suppresses multiplicative structure common to the target and reference spectra, including the source spectrum, interferometer and optical throughput, and extrinsic absorption. The same procedure was used for CI and BI data (Extended Data Fig. 4). Robustness was tested using reference spectra at $D/\varepsilon_0$ = 0.242, 0.253 and 0.094 V $nm^{-1}$. A reference with an intrinsic feature close to that of the target can partially cancel the sample response, but the low-energy feature near zero $D$ and its splitting into two branches at finite $|D|$ remained reproducible (Extended Data Fig. 5).

## Extraction of characteristic energies

To extract the characteristic transition energies, the normalized spectra were smoothed within each dataset to suppress high-frequency noise. We used a third-order Savitzky–Golay filter with a 13-point (3.5 meV) window for the spectrum and a 21-point (5.6 meV) window for the second derivative, with the same settings for both regimes. Because the higher-energy transition in the correlated-insulator regime appears as a broad shoulder rather than a peak, the transition energies were taken from local minima of the second derivative. Only minima at which the photocurrent exceeded 50% of the spectral maximum were retained. In the band-insulator regime, these minima agree with the peak maxima to within 1 meV (Extended Data Fig. 7 and Supplementary Table 1). The same procedure was applied to all spectra.

## Reproducibility in Device 2

Temperature-dependent spectra of Device 2 (Extended Data Fig. 3) reproduce the behaviour of Device 1 (Fig. 2f,g). In the BI regime ($D/\varepsilon_0$ = 0.345 V/nm), the peak at ~22 meV stays at nearly the same energy between 5 and 20 K. In the CI regime ($D/\varepsilon_0$ = 0.003 V/nm), the 21 meV feature broadens and becomes less defined with increasing temperature, accompanied by a redistribution of spectral weight over the low-energy range. Extended Data Fig. 8 compares spectra measured at positive and negative $D$ in both devices. In both devices, the CI feature splits into two branches with increasing $|D|$, the BI peak blue-shifts, and the evolution is nearly symmetric under reversal of $D$.

## Model Hamiltonian

In our theoretical calculations, we adopted the following two-band effective model (per spin-valley) $H_{\text{eff}}$ for pentalayer rhombohedral graphene, derived from the full ten-band tight-binding model[29]:

$$H_{\text{eff}} = \left[1 + \left(\frac{v_0 p}{\gamma_1}\right)^2 + \left(\frac{v_0 p}{\gamma_1}\right)^4 + \left(\frac{v_0 p}{\gamma_1}\right)^6 + \left(\frac{v_0 p}{\gamma_1}\right)^8\right]^{-1} H_{\text{eff},0} \, ,$$

$$H_{\text{eff},0} = \frac{v_0^5}{\gamma_1^4} \begin{pmatrix} 0 & (\pi^\dagger)^5 \\ \pi^5 & 0 \end{pmatrix} + \frac{\Delta}{2} \left[\sum_{n=0}^{4} \left(1 - \frac{n}{2}\right) \left(\frac{v_0 p}{\gamma_1}\right)^{2n}\right] \sigma_z$$

$$+ \left[\delta - \frac{2 v_0 v_4 p^2}{\gamma_1} \sum_{n=0}^{3} \left(\frac{v_0 p}{\gamma_1}\right)^{2n}\right] \sigma_0 + \left(\frac{v_0}{\gamma_1}\right)^2 \left[\frac{3\gamma_2}{2} - \frac{4 v_0 v_3 p^2}{\gamma_1}\right] \begin{pmatrix} 0 & (\pi^\dagger)^2 \\ \pi^2 & 0 \end{pmatrix}$$

$$+ \left[\frac{3 v_0 v_3^2 p^2}{\gamma_1^2} - \frac{v_3 \gamma_2}{\gamma_1}\right] \begin{pmatrix} 0 & \pi \\ \pi^\dagger & 0 \end{pmatrix} + \frac{2 v_0 v_3 v_4}{\gamma_1^2} p^3 \cos(3\phi_{\boldsymbol{k}}) \sum_{n=0}^{2} (2n + 1) \left(\frac{v_0 p}{\gamma_1}\right)^{2n} \sigma_0$$

$$+ v_3 \Delta \cos(3\phi_{\boldsymbol{k}}) \left[\frac{v_0^4 p^5}{\gamma_1^5} + \frac{3 v_0^6 p^7}{\gamma_1^7}\right] \sigma_z \, .$$

Here $\gamma_i$ and $\delta$ denote the Slonczewski-Weiss-McClure-type parameters for rhombohedral stacking[29], which should be distinguished from those used for bulk graphite[37]. The momentum $\boldsymbol{p} = (p_x, p_y)$ is measured from the valley center; $p = |\boldsymbol{p}|$, $\pi = \tau_z p_x + i p_y$, and $\phi_{\boldsymbol{k}} = \tau_z \tan^{-1}(p_y/p_x)$, with $\tau_z = \pm 1$ denoting the $K$ and $K'$ valleys. The Pauli matrices $\boldsymbol{\sigma}$ act in the low-energy sublattice space $(A_1, B_5)$. The parameter $\Delta$ is the potential difference between the two outermost layers, or between $A_1$ and $B_5$. The velocities are $v_i = \sqrt{3} a \gamma_i / (2\hbar)$, where $a$ is the graphene lattice constant. This model is valid up to the eighth order in $v_0 p/\gamma_1$, to the second order in $\gamma_3/\gamma_1$, and to the first order in $\gamma_2/\gamma_1$ and $\gamma_4/\gamma_1$. The values of these parameters have been extracted from our first-principles calculations and are summarized in Extended Data Table 1 (in meV).

Extended Data Fig. 9 plots the band structures of pentalayer rhombohedral graphene obtained by the ten-band tight-binding model and the two-band effective model, respectively, for the two cases, $\Delta = 0$ and $\Delta = 20$ meV. The two models agree well.

## Band-insulator spectra

To compare the BI spectra with the non-interacting response, we calculated the optical conductivity of the ten-band tight-binding model with the parameters in Extended Data Table 1.

The displacement field enters as a linear potential across the five layers with interlayer potential difference $\Delta$, and interband transitions are broadened by a Lorentzian of 1 meV half-width. As in the experiment, each calculated spectrum was divided by that of a small-gap reference ($\Delta = 5$ meV). The normalized spectra show negligible weight below the gap and a sharp onset at the band edge, as in the measured BI spectra (Extended Data Fig. 6a). For each Device 1 spectrum at positive $D$, $\Delta$ was adjusted to match the measured peak energy (Extended Data Fig. 6b); the fitted $\Delta$ and the resulting band gap are shown in Extended Data Fig. 6c.

## LAF–LPI phases and transitions

To account for the electron-electron interactions in pentalayer rhombohedral graphene and to obtain the spontaneously broken-symmetry ground states at charge neutrality[30], we apply a Hartree–Fock (HF) mean-field theory based on the effective model above[38]. The spin (s)-valley ($\tau$)-resolved HF Hamiltonian reads

$$H_{HF;\tau s}(\boldsymbol{k};\Delta) = H_{eff}(\boldsymbol{k};\Delta) + \Sigma^{H}(\boldsymbol{k}) + \Sigma^{F}_{\tau s}(\boldsymbol{k}),$$

where the Hartree (H) and Fock (F) self-energies were obtained self-consistently from a layer-resolved, long-range Coulomb interaction specific to the dual-gated geometry[67]. The calculations were performed with an effective dielectric constant $\varepsilon = 27$ on a $2001 \times 2001$ $\boldsymbol{k}$-space mesh near the $K/K'$ points. For every $\Delta$, the self-consistency loop was initialized with both LAF and LPI mass patterns. Each solution was iterated until the density matrix and total Hartree–Fock energy converged.

Our calculations show a first-order phase transition[38] at $\Delta = 8.7$ meV. At $\Delta = 0$, the ground state is a LAF state, and the two spin species have opposite spontaneous masses, giving a direct quasiparticle gap of 19.0 meV at K/K′ and an indirect gap of 15.35 meV over the Brillouin zone; the optical absorbance is governed by the direct gaps. Below the critical $\Delta$, the ground state remains in the LAF state because the signs of the two gaps are still opposite, though their amplitudes blue-shift and red-shift respectively[38]. Above the critical $\Delta$, the ground state becomes a LPI state, and the two spin species have the same gap. The converged HF quasiparticle states were used to calculate optical conductivity and to construct Fig. 4b.

Neither the LAF state nor the LPI state has a protected edge state around the sample, thereby exhibiting insulating behavior with edge conductance much smaller than $e^2/h$. By contrast, the three other possibly competing broken-symmetry states[30] are all topological and thus have protected edge channel with quantized edge conductance in units of $e^2/h$. Our two- and four-terminal resistances measured near zero $D$ both exceed $100\,\mathrm{k\Omega}$ at low temperatures and thus exclude any topological candidate states. The observed splitting into red-shifting and blue-shifting branches under finite $D$ further supports the identification of the observed state as the LAF state, consistent with the current self-consistent Hartree–Fock theory for the pentalayer system and the previous prediction for the bilayer system[30,38].

## Optical conductivity

Within the self-consistent Hartree–Fock mean-field theory, the two-dimensional longitudinal optical conductivity was evaluated using the Kubo–Greenwood expression:

$$
\begin{aligned}
\mathrm{Re}\,\sigma_{ii}^{\mathrm{2D}}(\omega) = {} & \frac{\pi e^2}{\hbar^2 \omega} \sum_{\xi,s} \sum_{n \neq m} \int_{BZ}^{BZ} \frac{d^2\boldsymbol{k}}{(2\pi)^2} (f_{n\boldsymbol{k}} - f_{m\boldsymbol{k}}) \\
& \times \left| v_{nm,\xi s}^{i}(\boldsymbol{k}) \right|^2 \delta_\eta (E_{m\boldsymbol{k}} - E_{n\boldsymbol{k}} - \hbar\omega)\,,
\end{aligned}
$$

where the velocity matrix elements are $v_{nm}^{i}(\boldsymbol{k}) = \langle u_{n\boldsymbol{k}} | \hat{v}_i | u_{m\boldsymbol{k}} \rangle$, with the operator $\hat{v}_i = \hbar^{-1} \partial_{k_i} H_{HF}(\boldsymbol{k})$. The broadened delta function $\delta_\eta$ represents the finite optical linewidth. For positive photon energy, $f_{n\boldsymbol{k}} - f_{m\boldsymbol{k}}$ selects transitions from occupied to empty mean-field states. Threefold rotational symmetry requires $\sigma_{xx} = \sigma_{yy}$; we therefore used $\sigma_{\parallel} = (\sigma_{xx} + \sigma_{yy})/2$ to suppress residual discretization anisotropy.

The absorbance displayed in Fig. 4b was obtained from the two-dimensional sheet conductivity in the thin-sheet approximation, $A(\omega) = Z_0 \mathrm{Re}\,\sigma_{\parallel}^{\mathrm{2D}}(\omega)$, where $Z_0 = 1/\varepsilon_0 c_0$ is the vacuum impedance. The theoretical calculations did not include the optical response of the surrounding dielectric stack, or the energy dependence of photocurrent generation and collection. The comparison with the photocurrent spectra in the main text was made at the level of resonance energies and their field evolutions, rather than the absolute spectral intensities. Note that the theoretical parameter $\Delta$ is the *screened* outer-layer potential difference; because its conversion from the experimental $D/\varepsilon_0$ depends on the detailed screening, no one-to-one mapping between them was imposed in the main text.

# Acknowledgements

Work from the Ashoori group (S.A., J.B., and R.A.) was supported by the U.S. Department of Energy, Office of Science, Basic Energy Sciences (ECMP), under Award No. DE-SC0026083. K.W. and T.T. acknowledge support from the CREST (JPMJCR24A5), JST and World Premier International Research Center Initiative (WPI), MEXT, Japan. F.Z. was supported by the US Department of Energy under grant number DE-SC0026583 and by the US National Science Foundation under grant number DMR-2414726. J.L. was supported by the Welch Foundation under grant number AT-2264-20250403 and by the US National Science Foundation under grant number DMR-2324033. F.Z. and J.L. acknowledge the Texas Advanced Computing Center (TACC) for providing supercomputing resources. This research used resources of the 22-IR-1 (FIS) and 22-IR-2 (MET) beamlines of the National Synchrotron Light Source II, a U.S. Department of Energy (DOE) Office of Science User Facility operated for the DOE Office of Science by Brookhaven National Laboratory under Contract No. DE-SC0012704. Operations at FIS are funded by NSF Synchrotron Earth and Environmental Science (SEES, EAR-2223273) and DOE/NNSA Chicago/DOE Alliance Center (CDAC, DE-NA0004153) cooperative agreements.

# Author contributions

L.J. conceived and supervised the experiment. D.K., J.S., Z.G.L., C.H., G.L.C., and Z.X.L. performed the photocurrent spectroscopy measurements. T.H.H., Y.Y., W.X., J.Y., and S.Y. fabricated the samples. D.K., J.S., Z.G.L., T.H.H., S.A., and J.B. carried out transport measurements. K.W. and T.T. grew hBN single crystals. J.L. performed the Hartree–Fock-based optical conductivity calculations under the supervision of F.Z. J.L., D.K., and F.Z. performed the theoretical analysis. D.K., J.L., F.Z., and L.J. wrote the paper with input from all authors.

# Competing interests

The authors declare no competing interests.

# Extended Data

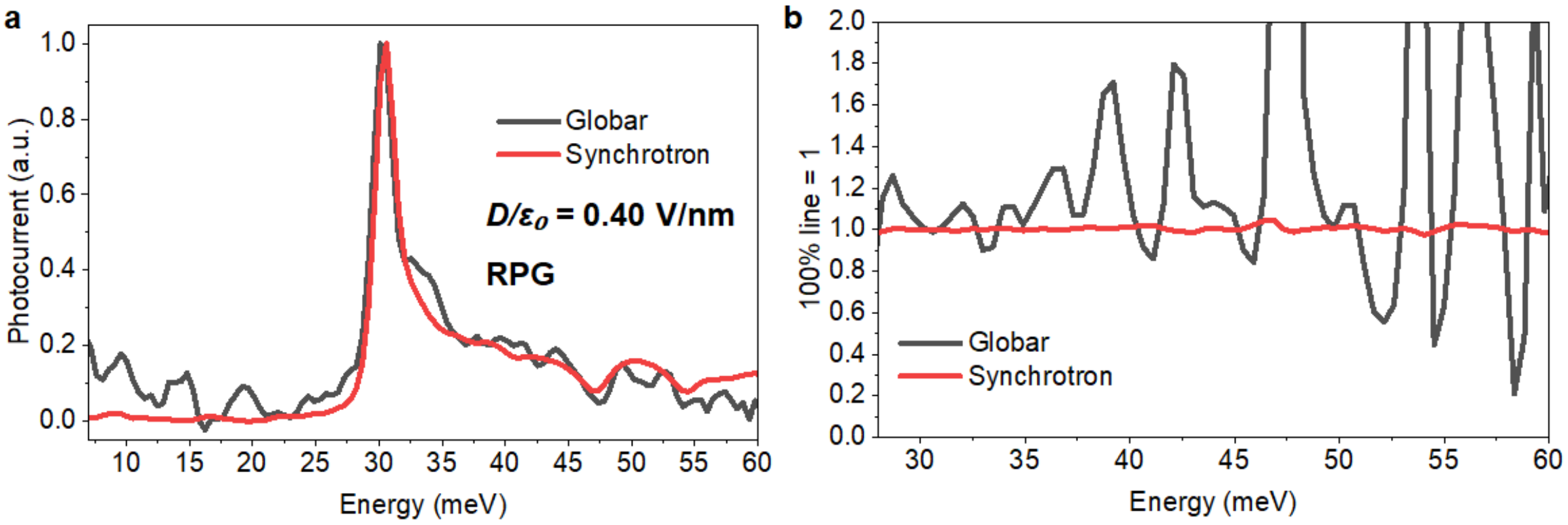

**Extended Data Fig. 1 | Signal-to-noise comparison between synchrotron and Globar sources on RPG.** All data are from RPG Device 2, measured on the same day with synchrotron radiation (red) and the Globar source (black). **a**, Photocurrent spectra in the far-infrared range. **b**, Ratio of two consecutively acquired spectra for each source (100% line). The standard deviation over 30–40 meV shows that synchrotron radiation gives ~40 times higher SNR than the Globar source.

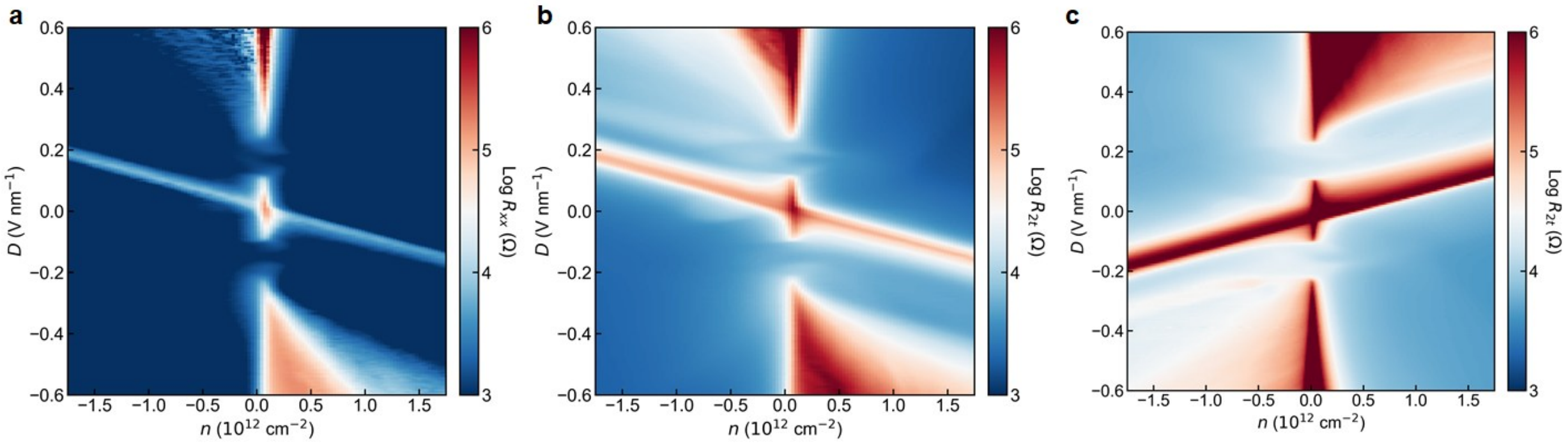

**Extended Data Fig. 2 | Low-temperature transport maps of RPG devices.** **a**,**b**, Four-terminal longitudinal resistance $R_{\mathrm{xx}}$ (**a**) and two-terminal resistance $R_{2\mathrm{t}}$ (**b**) of Device 1 as a function of carrier density $n$ and displacement field $D$ at $T = 300$ mK. The colour scale shows $\log(R/\Omega)$. **c**, $R_{2\mathrm{t}}$ of Device 2 at $T = 2$ K. Both devices show an insulating region centred at $n = D = 0$, where the resistance exceeds $10^5\ \Omega$, and a band-insulating region near charge neutrality at large $|D|$.

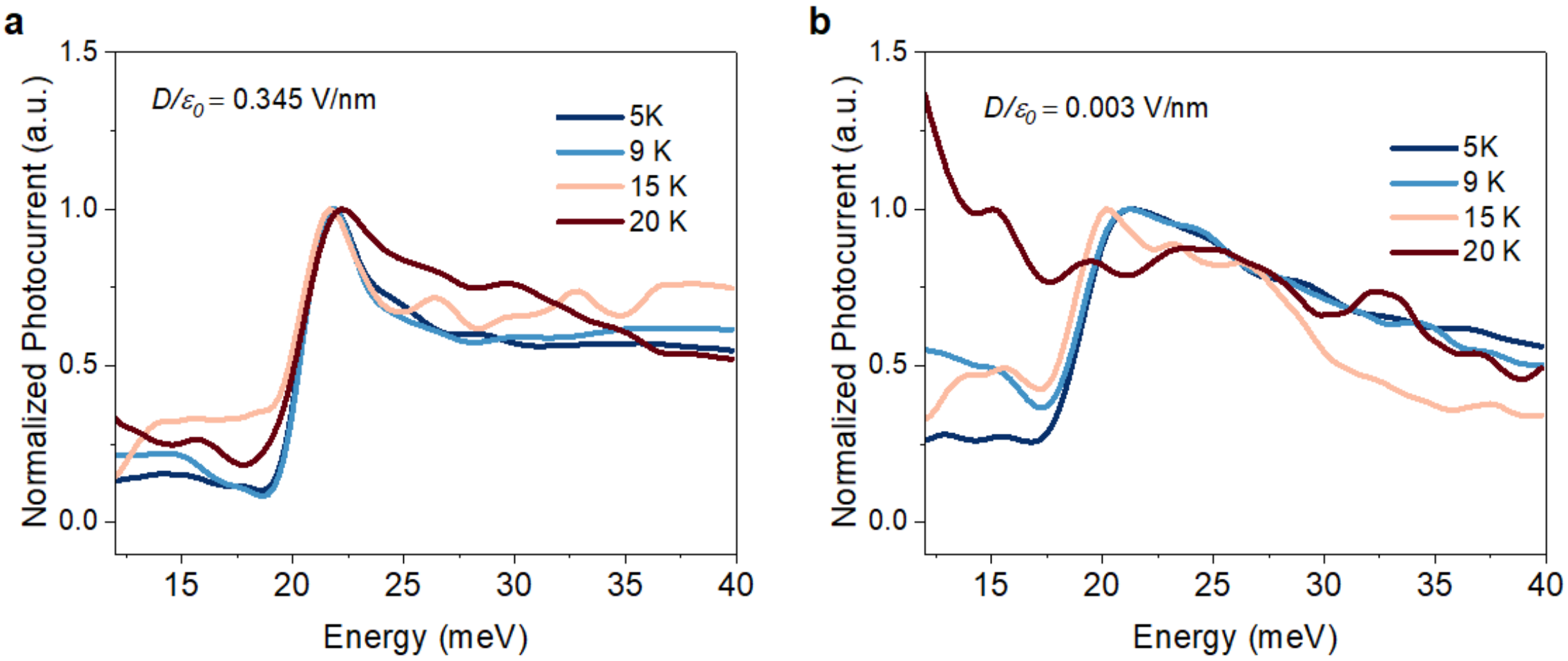

**Extended Data Fig. 3 | Temperature-dependent photocurrent spectra of Device 2.** Normalized spectra at $T = 5$, 9, 15 and 20 K in the BI regime at $D/\varepsilon_0 = 0.345$ V/nm (**a**) and in the CI regime at $D/\varepsilon_0 = 0.003$ V/nm (**b**). The BI peak stays at nearly the same energy as the temperature increases, whereas the 21 meV CI feature broadens and becomes less defined, accompanied by a redistribution of spectral weight over the low-energy range. This reproduces the behaviour of Device 1 in Fig. 2f,g.

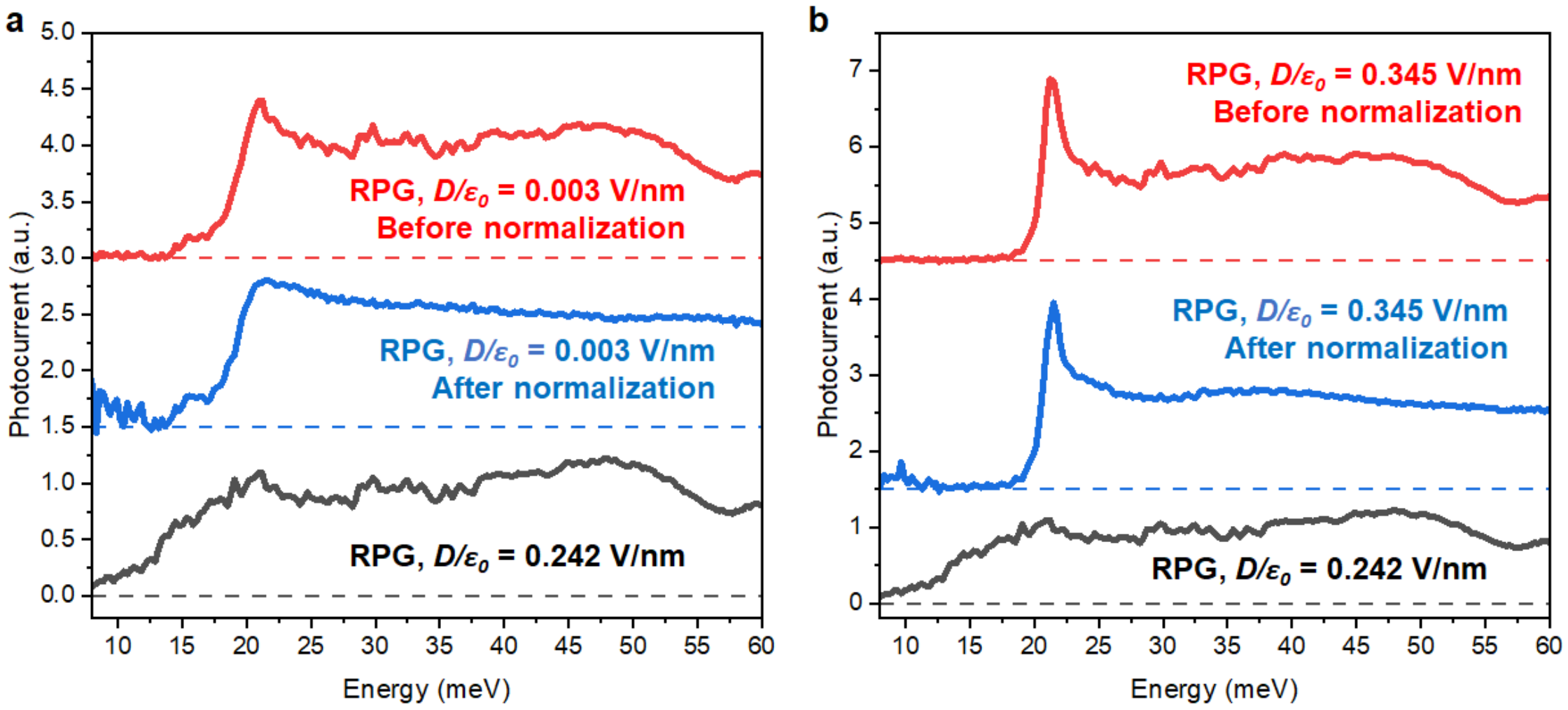

**Extended Data Fig. 4 | Normalization of photocurrent spectra (Device 2).** **a**, Raw spectrum at $D/\varepsilon_0 = 0.003$ V/nm (red), reference spectrum at $D/\varepsilon_0 = 0.242$ V/nm (black) and the normalized spectrum obtained by dividing the two (blue). **b**, Spectrum at $D/\varepsilon_0 = 0.345$ V/nm before (red) and after (blue) normalization, with the same reference (black). All spectra were measured at charge neutrality. Spectra are offset for clarity and dashed lines mark the baselines.

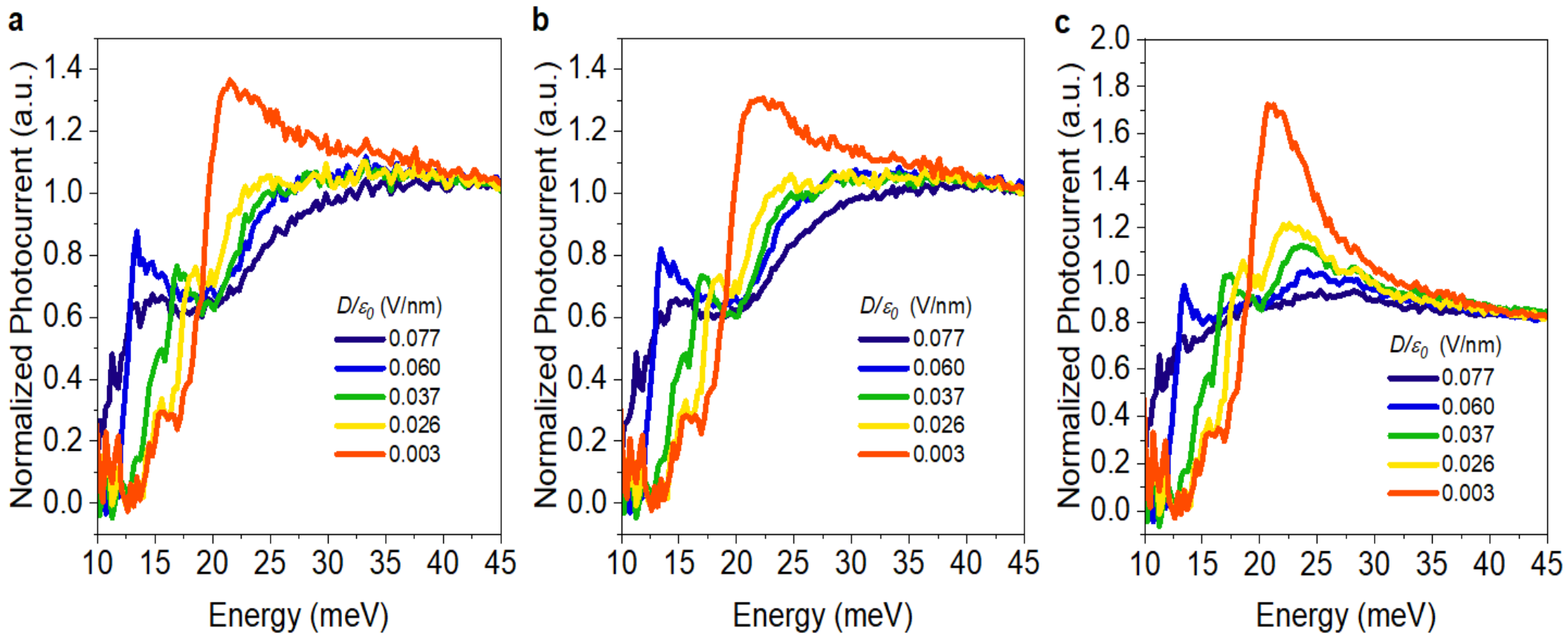

**Extended Data Fig. 5 | Dependence on the normalization reference (Device 2).** Correlated-insulator (CI) spectra at different $D$ normalized by reference spectra taken at $D/\varepsilon_0 = 0.242$ V/nm (**a**), 0.253 V/nm (**b**) and 0.094 V/nm (**c**). In **c**, the gap of the reference spectrum is close to that of the spectrum at $D/\varepsilon_0 = 0.077$ V/nm, so the features of that curve are partly cancelled. The single resonance at 21 meV near $D = 0$ and its splitting into two branches at finite $D$ appear for all three references.

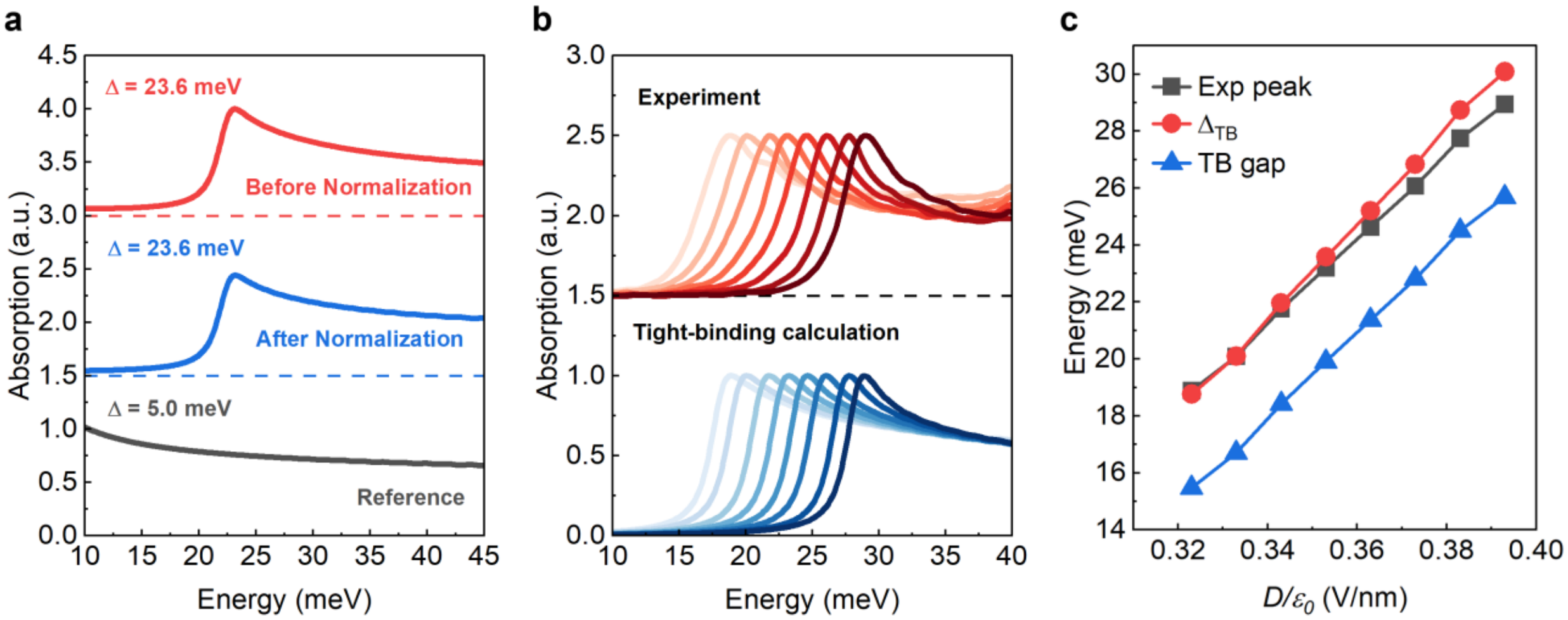

**Extended Data Fig. 6 | Tight-binding description of the band-insulator spectra.** **a**, Calculated optical absorption at $\Delta = 23.6$ meV before and after division by a small-gap reference calculated at $\Delta = 5.0$ meV. Dashed lines mark the vertical offsets. **b**, Normalized BI spectra of Device 1 at $D/\varepsilon_0 = 0.323–0.393$ V/nm in steps of 0.010 V/nm (top) and the corresponding tight-binding (TB) spectra (bottom). The fitted $\Delta_{TB}$ values, from lowest to highest $D$, are 18.8, 20.1, 22.0, 23.6, 25.2, 26.8, 28.7 and 30.1 meV. **c**, Measured photocurrent peak energy, fitted $\Delta_{TB}$ and TB band gap at the fitted $\Delta_{TB}$.

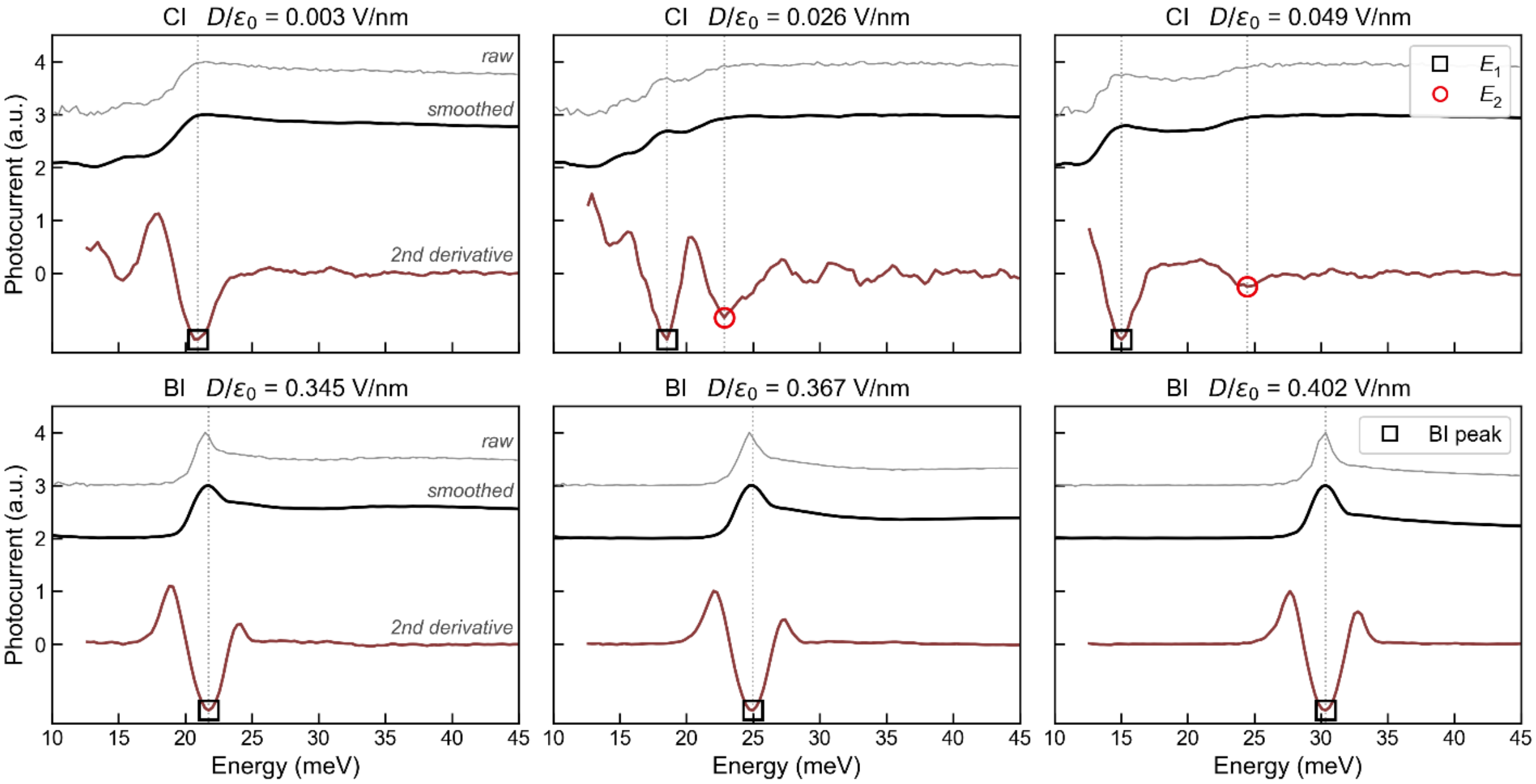

**Extended Data Fig. 7 | Assignment of transition energies from the second derivative (Device 2).** Representative CI (top) and BI (bottom) spectra at the indicated $D/\varepsilon_0$. Raw spectra (grey), Savitzky–Golay-smoothed spectra (black) and their second derivatives (dark red) are offset for clarity; each second derivative is normalized to its deepest minimum. Transitions are assigned to second-derivative minima: $E_1$ (black squares) and $E_2$ (red circles) in the CI regime, and the single dominant transition (black squares) in the BI regime. In the BI regime, the second-derivative minimum agrees with the spectral maximum to within 1 meV (Supplementary Table 1).

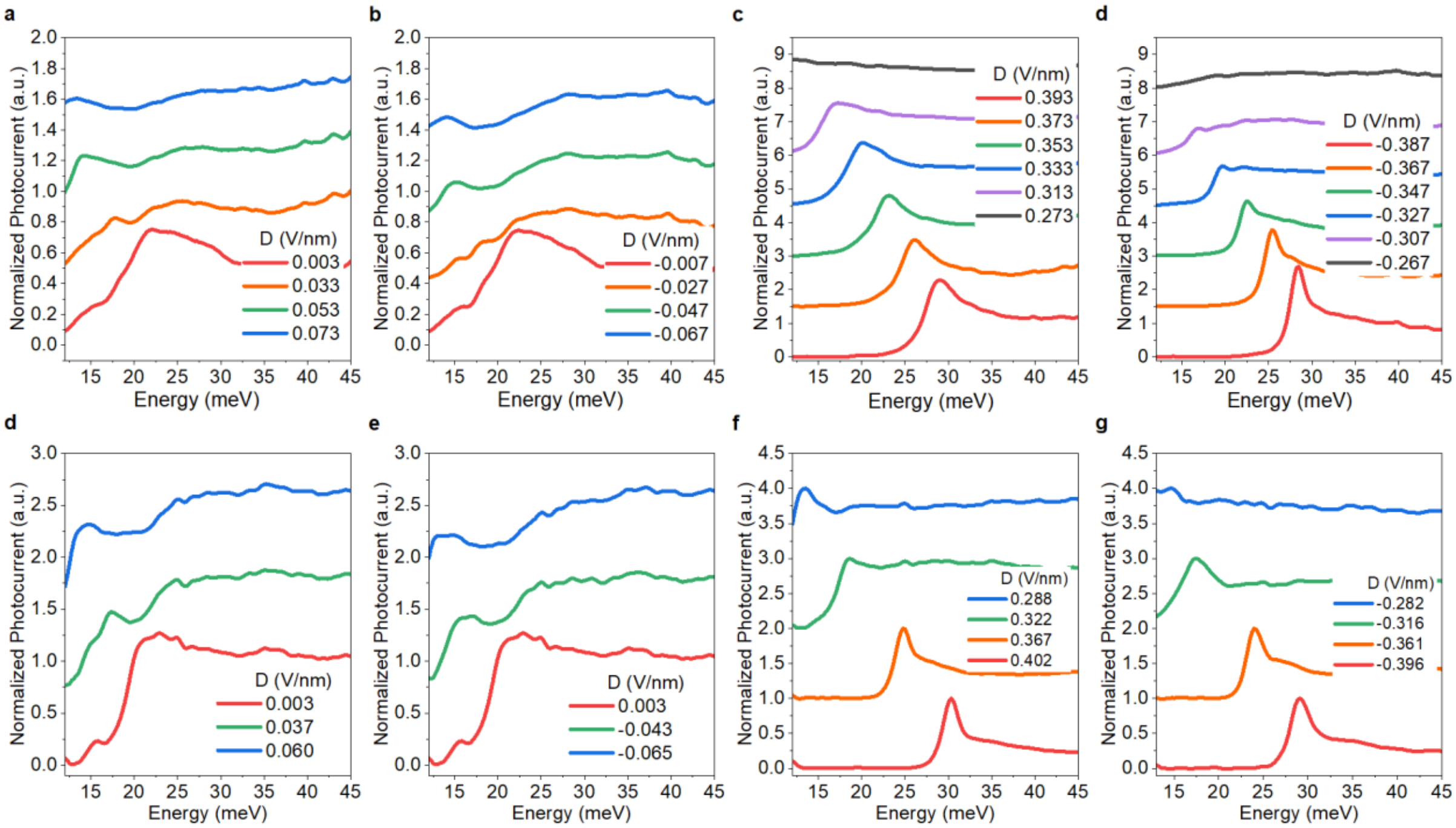

**Extended Data Fig. 8 | Spectra for both signs of $D$ in Devices 1 and 2.** **a**,**b**, CI spectra of Device 1 at positive (**a**) and negative (**b**) $D$. **c**,**d**, BI spectra of Device 1 at positive (**c**) and negative (**d**) $D$. **e–h**, Same as **a–d** for Device 2. All spectra were measured at $n = 0$. In both devices, the CI feature splits into two branches with increasing $|D|$ and the BI peak blue-shifts; the evolution is nearly symmetric under reversal of $D$.

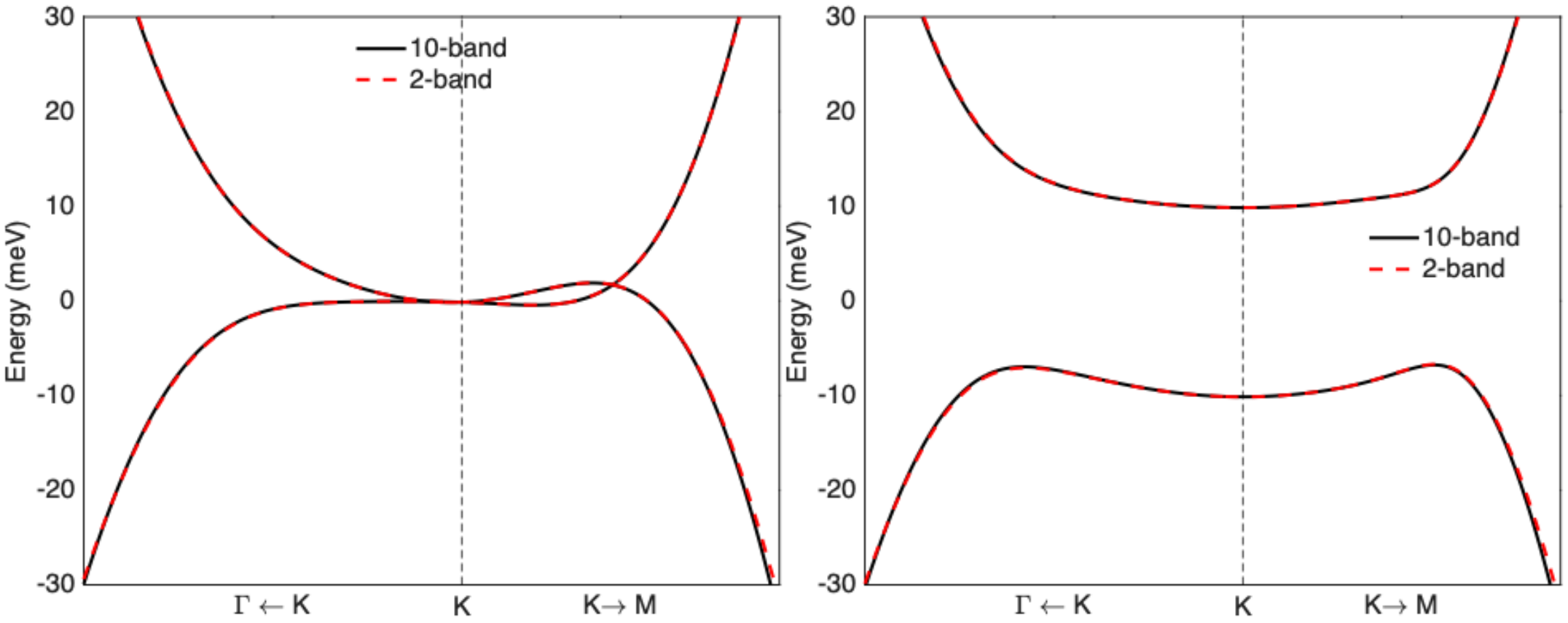

**Extended Data Fig. 9 | Two-band effective model compared with the ten-band tight-binding model.** Band structures of rhombohedral pentalayer graphene near the K point calculated with the ten-band tight-binding model and with the two-band effective model used in the Hartree–Fock calculations, for $\Delta = 0$ (left) and $\Delta = 20$ meV (right).

**Extended Data Table 1 | Parameters of the two-band effective model (meV).** Values extracted from first-principles calculations of rhombohedral pentalayer graphene and used in the Hartree–Fock calculations (Methods).

| $\gamma_0$ | $\gamma_1$ | $\gamma_2$ | $\gamma_3$ | $\gamma_4$ | $\delta$ |
| --- | --- | --- | --- | --- | --- |
| 3160 | 435 | −18.5 | −322 | −67.5 | −0.147 |